\documentclass[aps,twocolumn,prb,floatfix,showpacs,superscriptaddress]{revtex4-2}

\usepackage[utf8]{inputenc}
\usepackage{amsmath,amssymb,amsmath,amsthm,bm,graphicx}
\usepackage{newtxtext,newtxmath} 
\usepackage{booktabs}
\usepackage{placeins}

\DeclareUnicodeCharacter{0301}{\'{}}

\usepackage{xcolor} 
\usepackage[colorlinks=true,linkcolor=blue,citecolor=blue,urlcolor=blue]{hyperref} 

\begin{document}

\title{Vacancy and trimer reconstructions on polar CuI (111): stability, surface states, and work function}

\newcommand{\jena}{Institut f\"ur Festk\"orpertheorie und -optik, Friedrich-Schiller-Universit\"at Jena, Max-Wien-Platz 1, 07743 Jena, Germany}
\newcommand{\bochum}{Research Center for Future Energy Materials and Systems and Interdisciplinary Centre for Advanced Materials Simulation, Faculty of Physics and Astronomy, Ruhr University Bochum, Universitätsstraße 150, D-44801 Bochum, Germany}
\newcommand{\etsf}{European Theoretical Spectroscopy Facility (ETSF)}

\author{Preeti Sharma}
\affiliation{\bochum}
\affiliation{\jena}
\affiliation{\etsf}
\author{Tomas Rauch}%
\affiliation{\jena}
\affiliation{\etsf}
\author{Silvana Botti}
\email{silvana.botti@rub.de}
\affiliation{\bochum}
\affiliation{\jena}
\affiliation{\etsf}



\date{\today}

\begin{abstract}
Copper iodide (CuI) is a promising p-type transparent semiconductor for optoelectronic applications, yet the atomic and electronic structure of its polar (111) surface, the dominant orientation in epitaxial thin films, remains poorly understood. Using density functional theory, we investigate Cu-terminated and I-terminated CuI (111) surfaces with vacancy and trimer reconstruction models. Our structural analysis reveals that Cu-terminated surfaces with Cu vacancies and I-terminated surfaces with I vacancies exhibit nearly identical surface energies in the Cu-rich limit, reflecting equivalent polarity compensation, whereas the I-trimer reconstruction becomes the most stable termination under I-rich conditions. The Cu-vacancy reconstruction is semiconducting and free of states in the gap, making it suitable for hole transport applications, while the I-vacancy reconstruction on the I-terminated surface introduces dispersive Cu $s$-derived bands in the gap, close to the valence band edge. In contrast, I-trimer reconstructions introduce localized mid-gap surface states that can act as recombination centers. The calculated work functions range from 4.34~eV for the Cu-vacancy surface to 4.70~eV for the I-trimer surface, reflecting the distinct surface dipoles established by each reconstruction. These reconstruction-specific properties, which can be selected through the growth conditions, determine the susceptibility to oxygen-induced passivation or degradation, and the results offer atomic-level guidance for interface engineering and encapsulation in CuI-based transparent electronics and photovoltaic devices.
\end{abstract}


\maketitle


\section{\label{sec:level1}Introduction}

Copper iodide (CuI, an I-VII compound semiconductor) is the archetypal p-type transparent semiconductor, first reported by B{\"a}deker in 1907~\cite{yang2016room} and still attracting wide research interest~\cite{grundmann2013cuprous}. With a direct band gap of 3.1~eV, CuI is transparent across the entire visible range, and its hole mobility, exceeding 40~cm$^2$ V$^{-1}$ s$^{-1}$ in single crystals~\cite{yang2016room_1} and reaching 25~cm$^2$ V$^{-1}$ s$^{-1}$ in polycrystalline thin films~\cite{yang2020controllable}, is exceptional among p-type transparent materials. The p-type character arises intrinsically from native Cu vacancies, whose stability and ordering in Cu-poor bulk phases have been characterized theoretically~\cite{jaschik2019stable}. These properties make CuI attractive for thin-film transistors~\cite{liu2020high,liu2021engineering}, hole transport layers in solar cells~\cite{sun2016room,haggren2022cui}, and thermoelectric generators~\cite{yang2017transparent,kim2024exploring}, and have motivated interest in layered two-dimensional phases as well~\cite{seifert2021layered}.

Despite intensive investigation of the bulk and thin-film behavior of CuI, much less attention has been given to its surface properties. In particular, the polar (111) surface of $\gamma$-CuI is the most device-relevant, since CuI thin films typically grow with a preferential (111) orientation~\cite{grundmann2013cuprous,chen2025low}. The (111) surface of CuI is polar in nature, consisting of alternating charged Cu$^+$ and I$^-$ layers in a zincblende lattice. This arrangement leads to a divergent electrostatic potential, which if left uncompensated, results in significant surface instability. To mitigate the electrostatic divergence, the surface undergoes polarity compensation through mechanisms such as atomic reconstruction, altered stoichiometry, or charge redistribution~\cite{chen2019polar,strak2024charge}. Furthermore, surface structural transformations influence the material's electronic characteristics, such as surface dipole, band bending, and work function. In many cases, they introduce localized electronic states (surface states) in the mid-gap, which act as charge traps or recombination centers, impacting charge carrier dynamics and overall device performance~\cite{zare2025exploring,yang2022electronic}. Previous studies employing the generalized gradient approximation (GGA) within density functional theory (DFT) have investigated the structural and electronic properties of relaxed (1$\times$1) CuI surfaces, finding I-terminated orientations to be energetically preferred and predicting significant instability of the Cu-terminated (111) surface~\cite{zhu2013stability}; however, the 2$\times$2 vacancy and trimer reconstructions, which represent the primary mechanisms for polarity compensation of the (111) surface, and their consequences for the surface electronic structure and work function, have not been previously investigated.

Recent experiments by Ramadan \textit{et al.}~\cite{ramadan2016selecting} showed that polycrystalline CuI thin films along the (111) surface can terminate with either Cu or I atoms at the grain level. These distinct terminations template the growth of different phthalocyanine polymorphs, confirming termination-based surface chemistry that directs the interfacial molecular ordering. A particularly striking result is that a 0.4 eV work function difference was observed across grains with different terminations~\cite{ramadan2016selecting}. Additionally, \textit{ab initio} results indicate that the work function of CuI (111) is highly sensitive to the terminating layer. Charge transfer effects between ultrathin CuI films and metal substrates, mediated by either Cu or I termination, dominate over polarization alone, resulting in noticeable modulation of the surface work function~\cite{lee2020atomic}. Moreover, for the polar CuI (001) surface, the stable interface with  perovskite CsPbBr$_3$ was found to prefer Cu termination over I termination~\cite{welch2020density}. Different terminations, therefore, establish distinct interface dipoles and energy level alignments, underscoring the impact of surface termination on electronic potential and charge transport. Taken together, these results underscore that understanding the atomic structure of the CuI (111) surface is essential for rationalizing and controlling its device-relevant electronic properties.

In this work, we use DFT to systematically investigate vacancy and trimer reconstructions on Cu- and I-terminated CuI (111) surfaces. We determine the thermodynamic stability of competing reconstructions through surface energy calculations, and analyze their electronic structure via surface band structures, layer-resolved density of states, and work function calculations. The results are discussed in relation to polarity compensation mechanisms, the character of surface states, and the implications for oxygen-induced passivation or degradation in device applications. Section~\ref{sec:level2} describes the computational methodology, Section~\ref{sec:level3} presents and discusses the structural and electronic results, and Section~\ref{sec:level4} summarizes the conclusions.

\section{\label{sec:level2}Methodology}
\subsection{Structural calculations}

We performed DFT calculations using the Vienna \textit{Ab initio} Simulation Package (VASP)\cite{kresse1996efficient} with the projector-augmented-wave (PAW)~\cite{blochl1994projector} pseudopotential method. The electronic states 3p$^6$ 3d$^{10}$ 4s$^1$ and 5s$^2$ 5p$^5$ of Cu and I atoms, respectively, are treated as valence electrons and their wave functions are expanded in a plane wave basis. 

The equilibrium lattice parameter (a = 5.943 \AA) of bulk CuI was determined using the PBEsol functional~\cite{perdew2008restoring}. The value of the lattice parameter was obtained by fitting total energy-volume data to the Birch-Murnaghan equation of state~\cite{birch1947finite}, as shown in Fig.~S1 of the supplementary materials (SM). To identify the best-suited functional for our system, we performed bulk band gap calculations using different functionals, shown in Fig.~S2 in the SM. These calculations show that the generalized gradient approximation (GGA) functional PBE~\cite{perdew1996generalized} underestimates the band gap. PBEsol and the modified Becke--Johnson (mBJ)~\cite{tran2009accurate} meta-GGA-type potential are viable when computational cost must be kept low. Although the mBJ potential performs well for bulk band gaps, it is not recommended for slab or surface calculations, as it tends to diverge in the vacuum region where the electron density and kinetic energy vanish~\cite{yang2022electronic}. PBEsol has been shown to provide improved equilibrium structural properties such as lattice constants and surface energies of metals and semiconductors, because it restores the second-order density gradient expansion for exchange, making it well-suited for DFT calculations of solids and their surfaces~\cite{perdew2008restoring}. Non-local hybrid functionals such as PBE0~\cite{adamo1999toward} and HSE06~\cite{paier2006screened} yield accurate band gaps by improving the exchange-correlation energy. Nevertheless, PBE0 is not reliable for defect calculations and can fail to locate the correct Fermi level, because long-range Hartree-Fock exchange cannot be avoided in small supercells. HSE06 screens this long-range interaction and gives convergent defect properties~\cite{wu2023comparison}. In our case, HSE06 with a mixing parameter $\alpha = 0.36$ reproduces the experimental band gap. For the large supercells required by surface and interface calculations, however, hybrid functionals are computationally prohibitive~\cite{welch2020density}. Therefore, the semi-local PBEsol functional was used for all calculations.

\begin{figure}[ht]
\centering

\includegraphics[width=0.95\columnwidth]{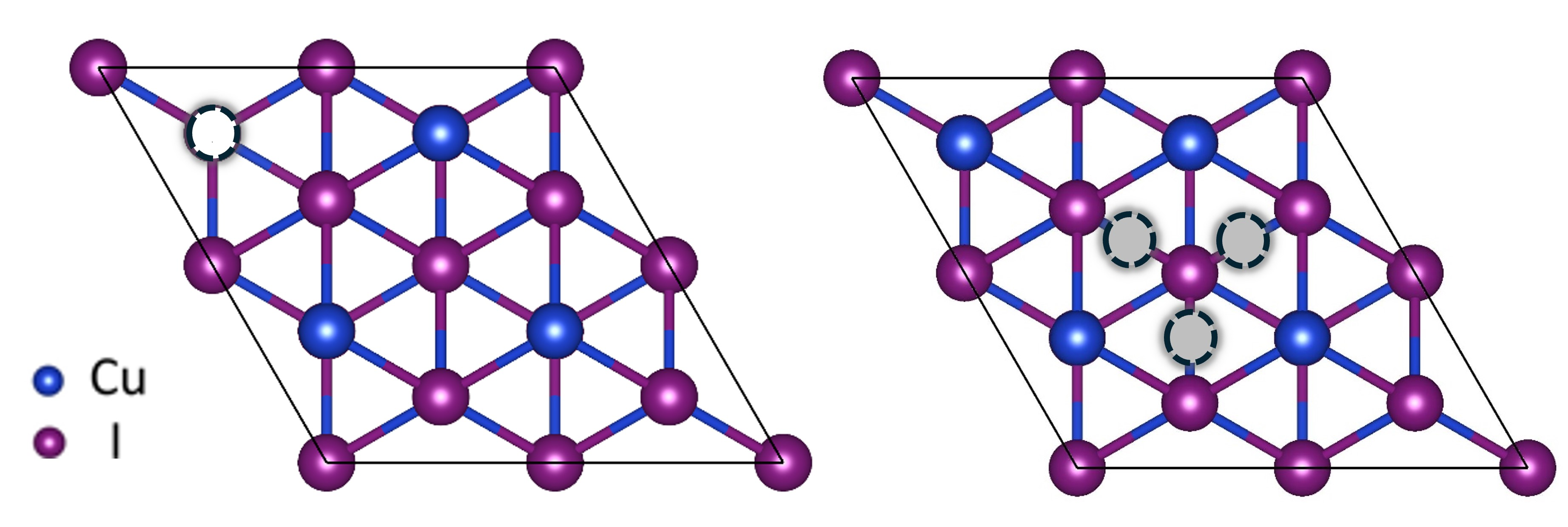}
\caption{Models for (a) vacancy (denoted by white color) buckling and (b) trimer (denoted by grey color) reconstruction.}
\label{models}
\end{figure}

The CuI bulk was cleaved along the [111] direction to obtain a 2D atomic layer (in-plane lattice parameter $a = b = 4.20$~\AA) using Material Studio~\cite{meunier2012introduction}. This 2D atomic layer was then repeated until the ninth Cu-I layer (i.e. 18 total layers ) to form a (1$\times$1) slab, and a 30~\AA\ vacuum region was added in the z-direction. Convergence tests confirmed that surface energies and electronic properties are well converged with respect to both slab thickness and vacuum width at these values. For the calculations of the local density of states (LDOS) and of the work function, the slabs are asymmetric: the surface under investigation is left free, while the opposite surface of the slab is saturated with pseudo-hydrogen atoms, so that the electronic states appearing in the gap can be attributed unambiguously to the surface of interest. A dipole correction is applied to remove the artificial electric field generated by the resulting asymmetry and to avert spurious interactions between periodic replicas~\cite{freysoldt2020generalized,li2012zinc}. The passivation scheme is described in detail below. Throughout this work, we call bulk-terminated the (1$\times$1) surface obtained by cleaving the bulk crystal, with all atoms at their bulk positions, and relaxed (1$\times$1) the same surface after geometry optimization. We reserve the term reconstruction for a change of the surface periodicity, here from (1$\times$1) to (2$\times$2), so that atomic displacements preserving the (1$\times$1) periodicity, however large, are referred to as relaxation. We adopted the reconstruction models established for (111) polar surfaces of zincblende III-V semiconductors, GaAs~\cite{romanyuk2015ab,ohtake2001surface}, InAs~\cite{taguchi2006stable,taguchi2005first}, and InSb~\cite{dong2023electronic} --  since all these compounds, including CuI, belong to the Type III polar surface classification of Tasker~\cite{tasker1979stability}, which is governed by the same electrostatic compensation requirements. The compensation requirement can be made quantitative. In a Type III stacking the macroscopic dipole vanishes when the terminating layer retains a fraction $R_1/(R_1+R_2)$ of its nominal charge, $R_1$ and $R_2$ being the two inequivalent interplanar spacings~\cite{noguera2000polar}. Along [111] in the zincblende structure the terminating plane lies at $R_1 = a\sqrt{3}/12 = 0.86$~\AA\ above the plane of the opposite species, to which it is bound by three tilted bonds, while the repeat distance is $R_1 + R_2 = a/\sqrt{3} = 3.43$~\AA. Exactly one quarter of the nominal charge of the terminating layer must therefore survive, so that removing one atom in four, that is a single vacancy per (2$\times$2) cell, delivers precisely the required compensating charge, neither more nor less. The electron counting rule leads to the same conclusion. On the Cu-terminated surface the (2$\times$2) Cu-vacancy leaves three Cu dangling bonds carrying $1/4$ electron each and exposes three I dangling bonds carrying $7/4$ electrons each, six electrons in total, which is exactly the number needed to fill the three I dangling bonds and leave the three Cu dangling bonds empty. The count is identical for the I vacancy on the I-terminated surface, with the roles of the two species interchanged. Both vacancy models are therefore autocompensated, and the (2$\times$2) periodicity follows from the $1/4$ ratio. The first model (panel (a) of Fig.~\ref{models}) removes one Cu or I atom from the (2$\times$2) Cu-terminated or I-terminated surface, creating a vacancy per surface unit cell; neighboring atoms then tilt or buckle toward the vacant site. The second model (panel (b) of Fig.~\ref{models}) places a trimer cluster (I or Cu) on the (2$\times$2) surface, where the three atoms reorganize to stabilize the surface without removing any atoms. Both models were applied to Cu-terminated and I-terminated surfaces.

\subsection{Surface energy and band structure calculations}

Electronic and ionic relaxations were carried out using the PBEsol functional to optimize both (1$\times$1) and reconstructed (2$\times$2) slabs up to nine layers. The total energies and Hellmann-Feynman forces acting on ions were converged to within 10$^{-3}$~meV and 1~meV/\AA, respectively. Spin-orbit coupling (SOC)~\cite{hobbs2000fully} was included in all calculations (including both (1$\times$1) and reconstructed surfaces) to account for the relativistic effects of the heavy iodine atom ($Z = 53$).  A kinetic energy cutoff of 450~eV and a $\Gamma$-centered k-point mesh were used: 8$\times$8 for the (1$\times$1) unit cell, which reduces to 4$\times$4 for the (2$\times$2) reconstructed supercells.  Van der Waals interactions were not included explicitly; their contribution to the surface energy differences between reconstructions is expected to be small compared to the dominant ionic and covalent bonding in this wide-gap semiconductor. The reconstructed CuI(111) surfaces investigated in this work involve changes in Cu–I coordination and surface charge compensation, and their relative stability is therefore expected to be dominated by ionic and covalent bonding interactions. Relaxed surface structures were visualized using VESTA~\cite{momma2011vesta}. 

The surface energy $\sigma_i$  (i represents Cu or I terminated surface) for the (001) surface can be calculated via the standard slab geometry method~\cite{schultz2021first} shown in Eq.~\ref{001_energy}, since the (001) slab can be constructed with identical top and bottom terminations.

\begin{equation}
\sigma{_i} =  \frac{1}{2}(E_{\rm tot} - n  E_{\rm bulk} - m E_{i})
\label{001_energy}
\end{equation}

where $E_{\rm tot}$ is the total energy of the slab, $n$ the number of bulk units, $E_{\rm bulk}$ the CuI bulk total energy, and $m$ the number of Cu or I surface atoms with energy $E_i$. Here, $E_{\rm bulk}$ was extracted from the slope of the total slab energy as a function of the number of layers (Fig.~S3 in the SM). Fiorentini \textit{et al.} demonstrated that the surface energy converges rapidly when the bulk energy is taken as this slope with respect to slab thickness~\cite{fiorentini1996extracting}.

\begin{figure}[ht]
\centering

\includegraphics[width=0.95\columnwidth]{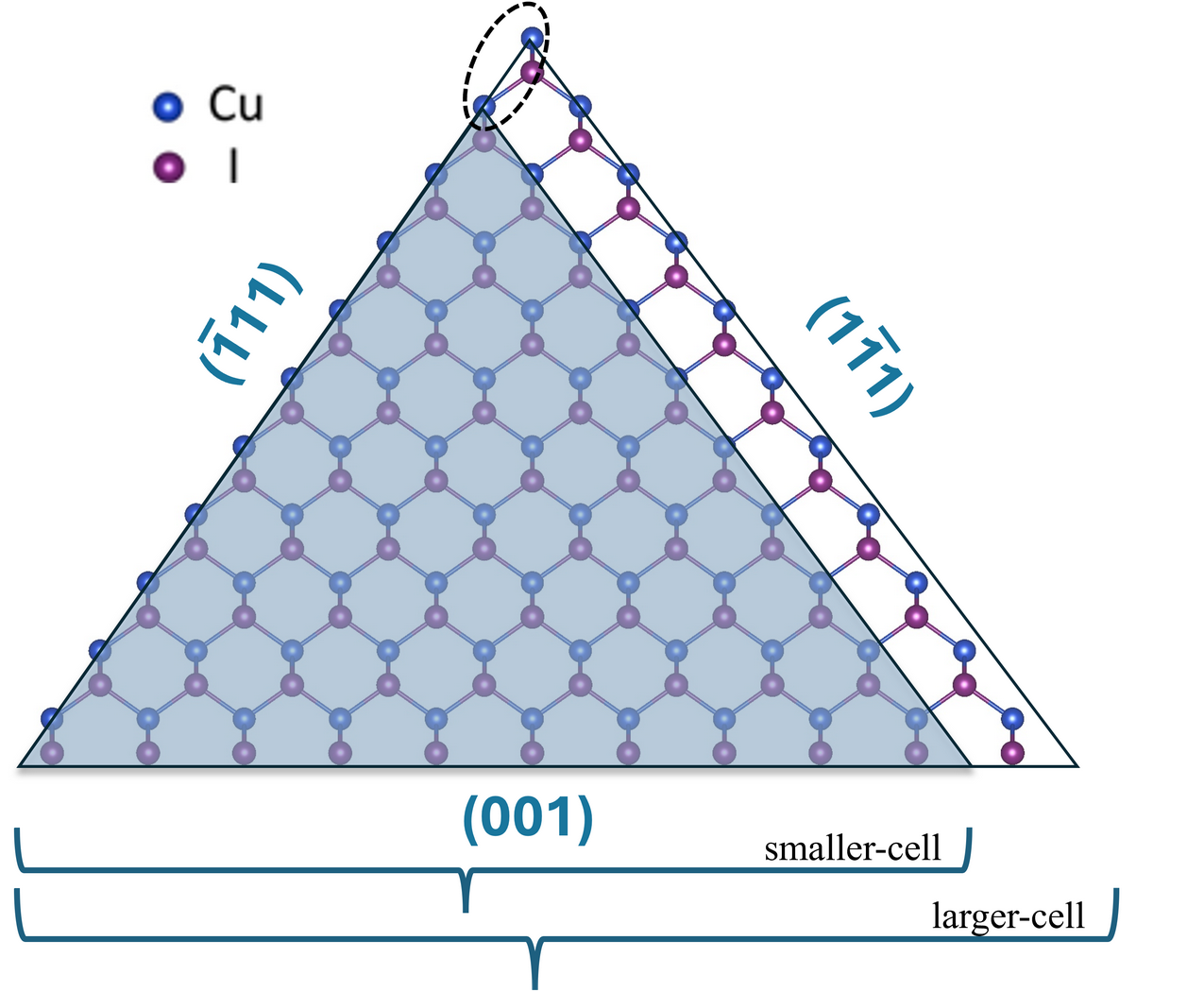}
\caption{Schematic diagram of the wedge method.}
\label{wedge}
\end{figure}

Since the (111) and ($\bar1\bar1\bar1$) polar surfaces cannot be independently treated using a conventional symmetry slab model, we instead use the wedge method proposed by Zhang \textit{et al.}~\cite{zhang2004surface}, which allows the surface energy of one polar face to be extracted without including its conjugate. The method employs a three-dimensional wedge-shaped supercell with a triangular cross-section. This wedge composed of two equivalent (111) facets and one (001) facet , while the interactions between adjacent facets form three ridge regions illustrated in the Fig.~\ref{wedge}. To eliminate the effect of the ridges, we calculated the energy difference between structurally similar wedges with different sizes. By subtracting the total energy of the larger wedge cell from that of the smaller wedge cell, the contribution from the bulk CuI units (unshaded region) is effectively removed, allowing us to isolate the energy associated with the (111) surface. The remaining energy comes from the exposed surfaces of the larger wedge, the excess energy (denoted by the ellipse) or the ridge energy $\delta E$ can be expressed as,

\begin{equation}
\delta E = E_{\rm larger-cell} - E_{\rm smaller-cell}
-  n  E_{\rm CuI} 
\label{excess_energy}
\end{equation}

The left-hand side represents the difference in total energy between the larger and smaller wedge cells, from which the $n$ times bulk CuI unit energies have been subtracted.

Since this wedge includes two equivalent (111) facets and one (001) facet, the ridge energy can also be expressed as, 

\begin{equation}
\delta E =
2\sigma_{111}
+
\sigma_{001}
\label{ridge_energy}
\end{equation}

Using the assumption that states, for a sufficiently large wedge geometry, ridge energy is size- independent. Therefore, on equating the Eq.~\ref{excess_energy} and Eq.~\ref{ridge_energy}, we get

\begin{eqnarray} 
\label{111_energy}
2\sigma_{\rm (111)} +  m' \sigma_{\rm (001)} = E_{\rm larger-cell} - E_{\rm smaller-cell} \\
-  n  E_{\rm CuI} = \delta E  \notag
\end{eqnarray}

where $\sigma_{\rm (111)}$ is the surface energy of the (111) surface, the factor of 2 accounts for the two (111) facets, and $m'\,\sigma_{\rm (001)}$ is the contribution from the (001) surface (here $m' = 1$). 

Subtracting the (001) surface energy via Eq.~\ref{111_energy} then yields twice the surface energy of the Cu-terminated (111) surface; the I-terminated energy is obtained analogously, with results given in Fig.~S4 in the SM. As a validation, the sum of both (111) surface energies from the wedge method agrees with the standard slab result to within 1.5~meV/\AA$^2$, confirming the reliability of the wedge approach. Two points deserve mention. First, the wedge structures were not relaxed, as their large size makes optimization computationally prohibitive. Second, as shown in Ref.~\cite{zhang2016pseudo}, pseudo-hydrogen passivation near the ridges is unstable and leads to inaccuracies, so that the wedges were left unpassivated. The reconstructed surface energies were instead obtained from slab calculations, by subtracting the energy of the unpassivated, bulk-terminated (1$\times$1) bottom surface from the total slab energy. To determine the surface energies for 2$\times$2 supercells, the total energy of the slab was first calculated. The contribution from the bulk-terminated (1$\times$1) bottom surface, whose energy was obtained independently using the wedge method, was then subtracted from the slab energy. The resulting energy corresponds to the surface energy of the desired reconstructed surface.

To facilitate the direct comparison between the electronic structures of the reconstructed (2$\times$2) and the (1$\times$1) surfaces, the band structure of the 2$\times$2 CuI supercell was unfolded onto the primitive Brillouin zone (BZ) of the (1$\times$1) CuI slab using the easyunfold package~\cite{zhu2024easyunfold}, an open-source Python code available at https://github.com/SMTG-UCL/easyunfold. Particular care was taken in constructing the slab models for the electronic-structure calculations. In asymmetrically terminated slabs, which are common for polar orientations, the lack of inversion symmetry leads to a net dipole moment perpendicular to the surface. This generates an artificial electric field across the vacuum region, which can distort the total energy and tilt the electrostatic potential through the slab, thereby shifting the electronic levels. To address this, a dipole correction~\cite{bengtsson1999dipole} was applied to eliminate the spurious electric field and ensure an accurate description of the surface electrostatics. Furthermore, surfaces with dangling bonds may introduce localized electronic states within the band gap that do not reflect the intrinsic behavior of the material. In such cases, surface passivation is required to saturate the dangling bonds and suppress the unphysical electronic states. The importance of proper surface passivation combined with dipole correction has been demonstrated by Wang and Oba~\cite{wang2023slab} for obtaining reliable band offsets at polar zinc-blende heterointerfaces. In our case, the passivation is applied exclusively to the surface opposite to the one under investigation, which is always left free, so that the reconstruction and its surface states are not affected. The Cu atoms terminating the bottom of the I-terminated slabs and the I atoms terminating the bottom of the Cu-terminated slabs were therefore saturated by pseudo-hydrogen ($^z$H) with 1.75 and 0.25 fractional electrons, respectively. These values were obtained from the formula for fourfold-coordinated structures, $z = (8-m)/4$, where $m$ is the number of valence electrons of the surface atom~\cite{wang2004first}, and the Cu--$^{7/4}$H and I--$^{1/4}$H bond lengths were 1.61 and 1.92~{\AA}, respectively~\cite{wang2012passivation}. Since the fractional charge of each pseudo-hydrogen equals the charge that a bulk neighbour would contribute to the bond, the passivated bottom surface neither donates nor accepts electrons, and the electron count and the electrostatics of the slab are determined by the surface under investigation alone, as for a semi-infinite crystal. In an unpassivated asymmetric slab, instead, charge is transferred between the two uncompensated polar surfaces, so that the occupation of the surface states and the position of the Fermi level reflect both surfaces. Both the reconstructed and the (1$\times$1) slabs were therefore treated with bottom-surface passivation and dipole correction. 

The effective band structure (EBS) method was employed, in which the spectral weight $A(\mathbf{k},E)$ represents the probability that a supercell eigenstate at energy $E$ is represented by a primitive-cell Bloch state at wave vector $\mathbf{k}$~\cite{popescu2012extracting,popescu2010effective}. A non-self-consistent field (NSCF) calculation was performed on the 2$\times$2$\times$1 supercell using the charge density obtained from a self-consistent field (SCF) calculation, with the k-points generated by easyunfold along the high-symmetry path $\bar{\Gamma} \rightarrow \bar{M} \rightarrow \bar{K} \rightarrow \bar{\Gamma}$ in the hexagonal surface BZ. Spin--orbit coupling (SOC) was included in the unfolding calculation to capture the relativistic effects arising from the heavy Cu and I atoms. Due to the large number of k-points required for unfolding, the k-point set was divided into individual high-symmetry path segments ($\bar{\Gamma} \rightarrow \bar{M}$, $\bar{M} \rightarrow \bar{K}$, $\bar{K} \rightarrow \bar{\Gamma}$), with each segment treated as an independent NSCF calculation. The spectral weights from the three segments were then joined in order along the full path, using a common energy reference and spectral-weight scale. Each reconstructed surface is therefore shown as a single continuous EBS along $\bar{\Gamma} \rightarrow \bar{M} \rightarrow \bar{K} \rightarrow \bar{\Gamma}$. Splitting the k-path was done only to reduce computational cost and does not affect the unfolded spectra.

\subsection{Local density of states calculations}

To investigate the electronic properties of the most stable reconstructed surfaces, we combined three complementary analyses, all performed on the same passivated, dipole-corrected slabs used for the band structures (Sec.~\ref{sec:level2}B). First, the local density of states (LDOS) was obtained with DensityTool~\cite{lodeiro2022densitytool}, a post-processing tool that uses the band- and wave-vector-resolved charge densities calculated with VASP to resolve the electronic states in energy and position across the slab, thereby identifying states localized at the surface and their occupation. Second, the orbital character of these states was determined from the projected density of states (PDOS), calculated by projecting the Kohn–Sham wavefunctions onto the $s$, $p$ and $d$ orbitals of the Cu atoms and the $s$, $p$ orbitals of the I atoms (LORBIT = 11 in VASP) and summing over all atoms of each species in the slab; the PDOS at the energies where the LDOS shows surface-localized states gives the orbital composition of those states. Third, the local electrostatic potential and the work function, $\Phi = E_{\rm vacuum} - E_{\rm Fermi}$, were obtained from the LOCPOT~\cite{welch2022hybrid} file generated by VASP. The slab setup is essential for all three quantities. Without the dipole correction, the artificial electric field across the vacuum region would tilt the electrostatic potential and shift the apparent vacuum level, giving an incorrect $\Phi$. Without passivation, charge transfer from the bottom surface would alter the occupation of the surface states and the position of the Fermi level. With both in place, these quantities are determined by the surface under investigation alone. Finally, some care is needed in interpreting the Fermi level. Our slabs are undoped, so for a slab with a band gap the Fermi level has no physically defined position within the gap and is placed, by convention, at the valence band maximum (VBM). This does not apply when a surface state is partially occupied, in which case the Fermi level is pinned within that surface band. For semiconducting slabs, the calculated $\Phi$ therefore corresponds to the ionization potential of the surface, and the carrier type of a real CuI surface, which is set by the bulk doping and by band bending in the space-charge region beneath the surface, cannot be inferred from these calculations.

\begin{figure*}[tbp]
\centering
\includegraphics[width=0.9\textwidth]{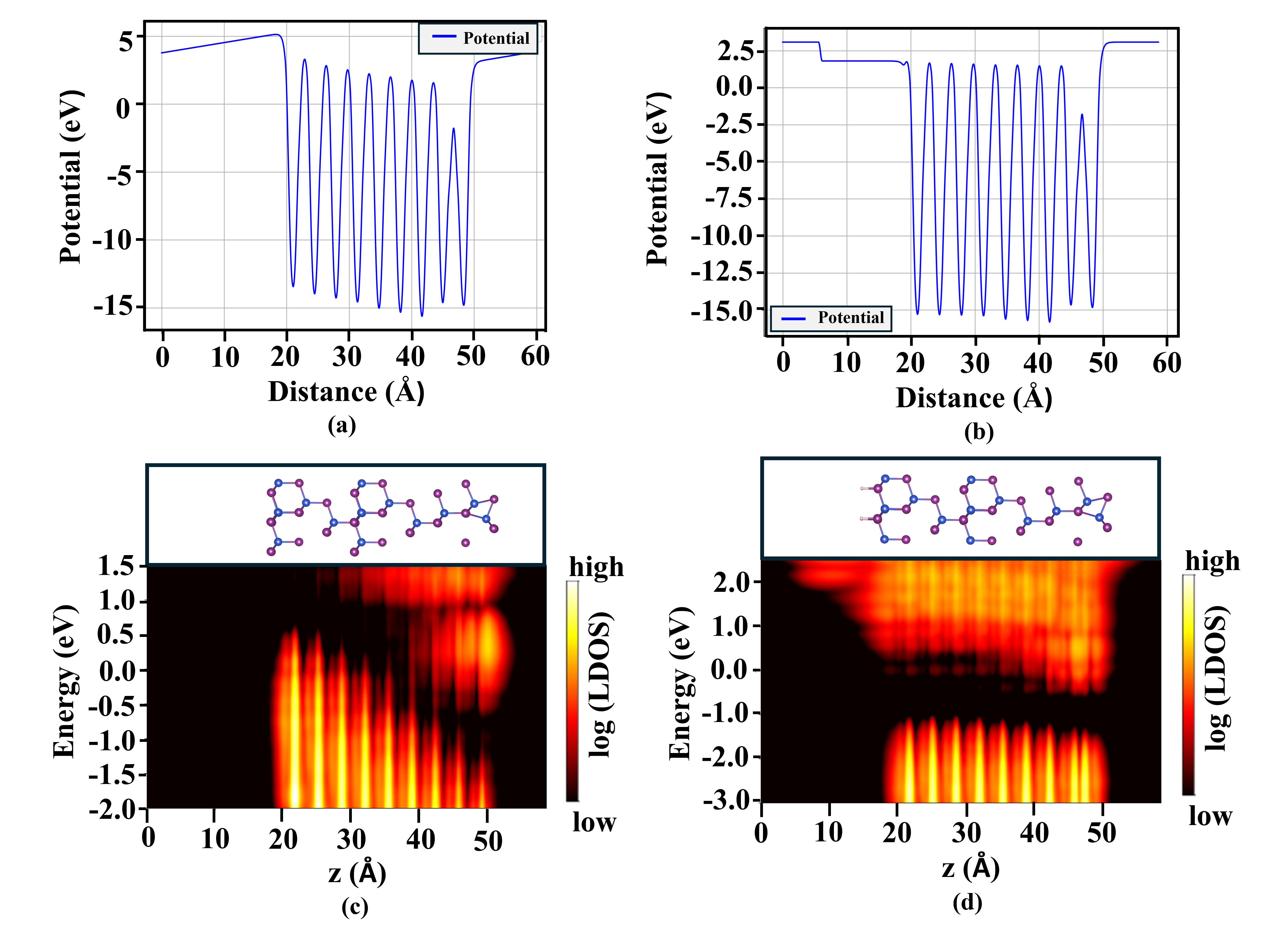}
\caption{(a), (b) Local potential along the $c$-axis and (c), (d) LDOS plots without and with dipole correction and pseudo-hydrogen passivation of the bottom surface, respectively, for the relaxed (1$\times$1) Cu-terminated (111) surface. The pseudo-hydrogen atoms saturating the bottom surface are visible at the left edge of the slab in the inset of panel (d).}
\label{pass}
\end{figure*}

To validate the passivation and dipole correction setup, Fig.~\ref{pass} shows LDOS calculations for the relaxed (1$\times$1) Cu-terminated (111) surface. As shown in panel (b), the dipole correction eliminates the artificial tilt of the electrostatic potential in the vacuum region (shown in panel (a)), yielding the corrected LDOS in panel (d) and confirming the metallic character of this surface. For all LDOS calculations we used the semi-local PBEsol functional. Although PBEsol improves structural properties for solids, it retains the inherent limitations of semi-local functionals, namely the underestimation of band gaps and the absence of the derivative discontinuity, which affects the quantitative accuracy of the LDOS particularly for unoccupied states. Furthermore, the self-interaction error in semi-local functionals tends to over-delocalize electronic states~\cite{cohen2008insights,mori2008localization}, which can cause LDOS peaks associated with surface atoms to appear broadened or shifted and may affect the energy position of surface-derived states. Therefore, the LDOS results are interpreted primarily at a qualitative level. To assess the reliability of this approach, we compare PBEsol and HSE06 ($\alpha = 0.36$) LDOS calculations for the relaxed (1$\times$1) Cu-terminated (111) surface, which is small enough to be tractable with a hybrid functional (see Fig.~S5 in SM). HSE06 yields a band gap in good agreement with the experimental value of 3.1~eV, whereas PBEsol underestimates it, as expected for a semi-local functional. Crucially, however, the qualitative features of the LDOS are consistent between the two functionals: both reproduce the metallic character of the relaxed (1$\times$1) surface, with the Fermi level residing in the conduction band, and the overall distribution of electronic states near the band edges agrees well. This agreement validates the use of PBEsol for the reconstructed surface supercells, for which hybrid functional calculations are computationally prohibitive, and supports the reliability of the qualitative conclusions drawn from the PBEsol LDOS throughout this work.

\section{\label{sec:level3}Results and discussion}

\subsection{Structural properties}

\begin{figure*}[tbp]
\centering

\includegraphics[width=0.8\textwidth]{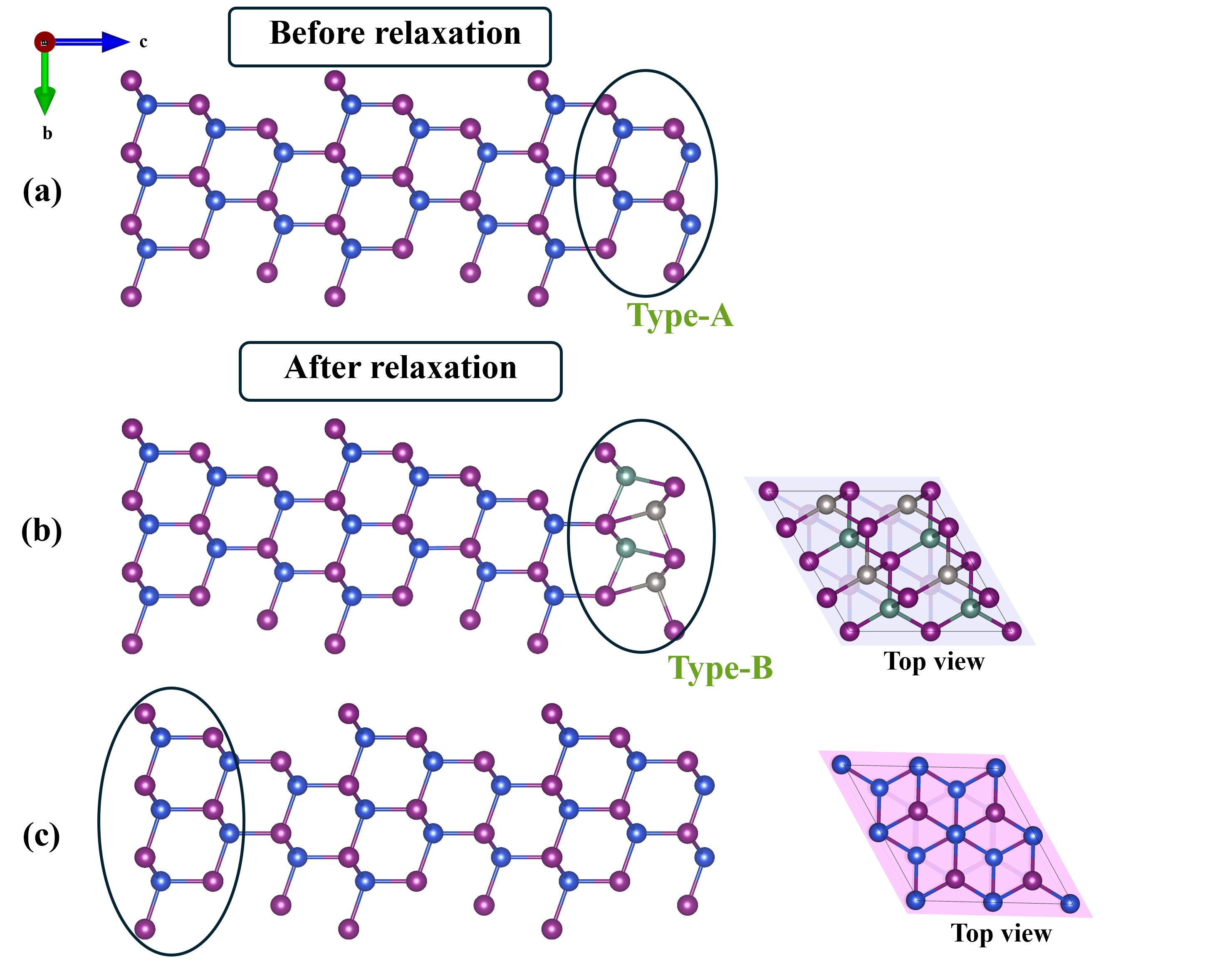}
\caption{(a) Bulk-terminated (1$\times$1) (111) surface, (b) relaxed (1$\times$1) Cu-terminated surface where silver and green colors represent the Cu atoms in the first and second copper layers, and (c) relaxed (1$\times$1) I-terminated surface.}
\label{unrecons}
\end{figure*}

We observed that the bulk-terminated (1$\times$1) slab with nine Cu-I layers undergoes relaxation; Cu atoms on top attain their equilibrium when they move down and gain their fourth missing bond. This forms a monolayer of $\beta$-CuI~\cite{peng20232d} on the surface shown in Fig.~\ref{unrecons}, consistent with the prediction that the layered $\beta$ phase is stable in two-dimensional form~\cite{seifert2021layered}. The strong inward relaxation of the Cu-terminated surface is consistent with the large layer rotation angle ($\omega = 37.8^\circ$) reported by Zhu \textit{et al.}~\cite{zhu2013stability} for the relaxed (1$\times$1) Cu-terminated (111) surface using GGA-PBE, confirming that this termination is inherently unstable toward reconstruction. On the other hand, the I-terminated surface showed slight displacement in the atomic positions. 

We studied two cases of 2$\times$2 Cu-terminated reconstructed surfaces depending on their local bonding environment, namely, type A, in which the reconstruction is built on the bulk-terminated (1$\times$1) surface, where Cu atoms are coordinatively unsaturated, and type B, in which it is built on the relaxed (1$\times$1) surface, where Cu atoms are coordinatively saturated (see Fig.~\ref{unrecons}). The calculated surface energies (Fig.~S8 and Fig.~S9 in the SM) show that type B structure is energetically unfavorable for the I-trimer reconstruction, whereas the Cu-vacancy reconstruction exhibits comparable surface energies for both type A and B. Since type A provides the lower-energy configuration for the trimer reconstruction and yields equivalent stability for the vacancy reconstruction, we focus primarily on type A surfaces in the following discussion (more details on the type B reconstructed surfaces and surface energies can be found in Fig.~S6, Fig.~S8 and Fig.~S9 in the SM). 

\begin{figure*}[htbp]
\centering

\includegraphics[width=0.9\textwidth]{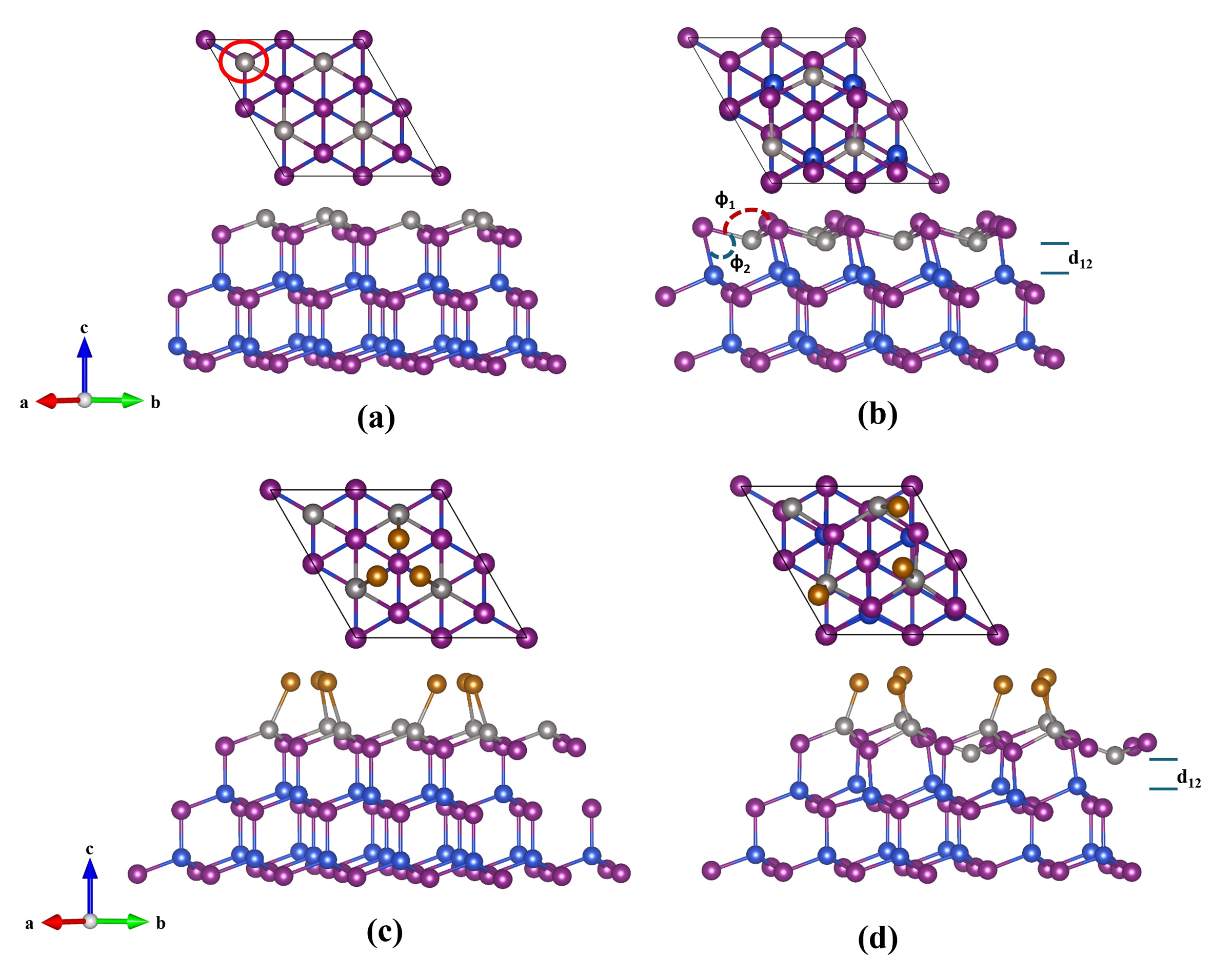}
\caption{Cu-terminated surface with Cu-vacancy in the first Cu-layer (a) and (b) before and after relaxation, respectively, and with I-trimer (orange color) (c) and (d) before and after relaxation, respectively.}
\label{str}
\end{figure*}

The interplanar distance d$_{12}$ (panel (b) of Fig.~\ref{str}) for the type A Cu-terminated surface with a Cu-vacancy shows a significant reduction of $\sim$37\% . There is a downward displacement of 1.53~\AA\ in the first layer Cu atoms which saturates the electronic charge at the surfaces. Additionally, the angular changes from the initial structure to the relaxed atoms I-Cu-I, i.e. $\Delta\phi_1$ ($\phi_1$-$\phi{_1'}$) (2.15\textdegree), and also to relaxed atoms Cu-I-Cu, i.e. $\Delta\phi_2$ ($\phi_2$-$\phi{_2'}$) (44.49\textdegree) in the first layer are shown in panel (b) of Fig.~\ref{str}. This behavior is likely due to a strong Coulombic attraction causing the copper atoms in the first layer to move toward the iodine atoms in the sub-layer and attain a low energy configuration. For the I-trimer reconstructed surface, a moderate reduction of $\sim$18\% in the interplanar distance was observed (panel (d) of Fig.~\ref{str}). The I-trimer on top of the surface effectively saturates the dangling bonds and sterically repels the iodine atoms in the sublayer, preventing the deep inward relaxation of Cu atoms except for one, and that one Cu atom showed a downward movement of 1.51 \AA.





\begin{figure*}[tbp]
\centering

\includegraphics[width=0.9\textwidth]{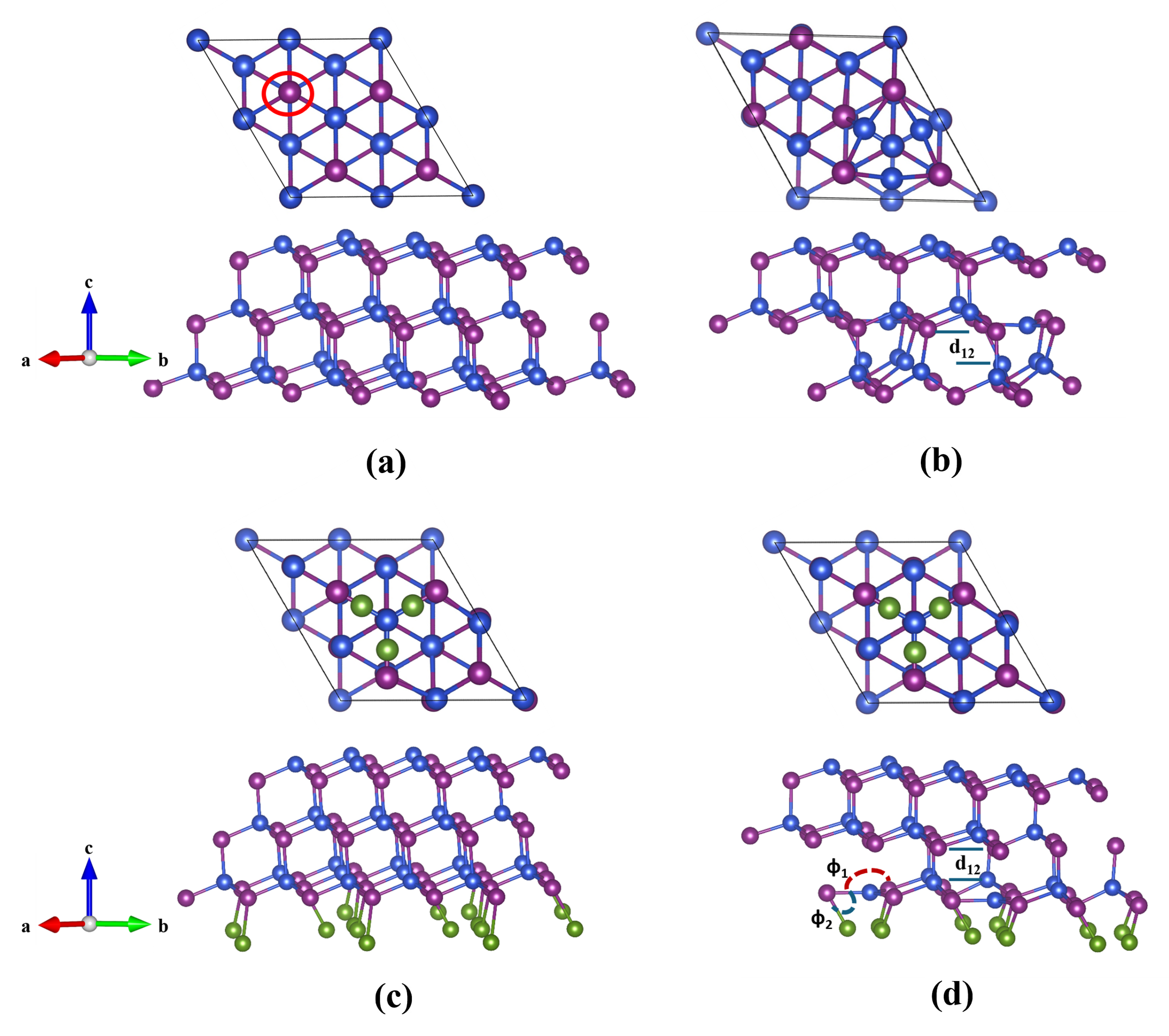}
\caption{I-terminated surface with I-vacancy (a) and (b) before and after relaxation, respectively, and with Cu-trimer (green color) (c) and (d) before and after relaxation, respectively.}
\label{strI}
\end{figure*}

\begin{table}[ht]
\caption{\label{tab:table1} Structural parameters calculated for reconstructed surfaces after optimization; d$_{12}$ represents the interplanar distance, ($\Delta^{Cu1}_z$,  $\Delta^{Cu1}_y$, $\Delta^{Cu2}_z$) are the shifts of Cu atoms in the first and second layers along the z and y directions, ($\Delta\phi_1$, $\Delta\phi_2$) are the angular changes for the Cu atom and I atom, respectively.}
\begin{ruledtabular}
\begin{tabular}{lccccc}
 &\multicolumn{2}{c}{\textbf{Cu-terminated (type-A)}}&\multicolumn{2}{c}{\textbf{I-terminated}} \\
 & Cu vac. & I trim. & I vac. & Cu trim. & Bulk \\
\hline
$d_{12}$ (\AA)      & 1.60 & 2.09 & 2.18 & 2.30 & 2.57 \\
$\Delta z_{\text{Cu1}}$ (\AA) & -1.53 & -1.51 & -- & +0.82 & -- \\
$\Delta y_{\text{Cu1}}$ (\AA) & -- & -- & -0.95 & -- & -- \\
$\Delta z_{\text{Cu2}}$ (\AA) & -- & -0.52 & +1.04 & -- & -- \\
$\Delta\phi_1$ (deg) & 2.15 & -- & -- &9.06 & -- \\
$\Delta\phi_2$ (deg) & 44.49 & -- & -- & 26.03 & -- \\
\end{tabular}
\end{ruledtabular}
\footnotesize{$`+'$ represents an outward shift and $`-'$ represents an inward shift of atoms.}
\end{table}

For the I-terminated reconstructed surface where an I atom is missing, the neighbouring Cu atoms move slightly inward to compensate for the I-vacancy, resulting in a $\sim$15$\%$ contraction in the interplanar distance $d_{12}$ (panel (b) of Fig.~\ref{strI}). In contrast to the cation (Cu$^+$) vacancy case, the anion (I$^-$) vacancy shows moderate reduction because Cu atoms are smaller in size and the remaining I$^-$ ions still provide the electrostatic repulsion, preventing further inward movement. In the case of the Cu-trimer at the top of the I-terminated surface shown in panel (d) of Fig.~\ref{strI}, this reconstructed surface has a slight compression in $d_{12}$, which is $\sim$10$\%$, that leads to bent or distorted bonds in the first layer (angular changes in I-Cu-I $\Delta\phi_1$ ($\phi_1$-$\phi{_1'}$) and Cu-I-Cu $\Delta\phi_2$ ($\phi_2$-$\phi{_2'}$) are 9.06\textdegree and 26.05\textdegree, respectively). A key point here is that the Cu atom just beneath the trimer moves upward and loses its vertical coordination; this happens because the nearby iodine atoms and rearranged surface cause a pull that lifts it slightly. As Cu atoms are small and mobile, this upward shift helps the system lower its overall energy, despite ending up with fewer bonds than in the bulk. In both the reconstructed Cu- and I-terminated surfaces, the vertical (along the z-axis) and lateral (along the y axis) shifts of Cu atoms are listed along with other structural parameters in Table~\ref{tab:table1}.

\subsection{Surface energy calculations}

\begin{table}[ht]
\caption{\label{tab:table2}Surface energy calculations at $\Delta\mu_{\mathrm{Cu}}=0$ (Cu-rich limit) for both the relaxed (1$\times$1) and the reconstructed (2$\times$2) surfaces in meV/\AA$^2$. The (1×1) values are obtained from relaxed slabs and are therefore not directly comparable with the bulk-terminated values given in section 4 of the Supplemental Material. } 
\begin{ruledtabular}
\begin{tabular}{lcc}
\textbf{Surface model} & \textbf{(001)} & \textbf{(111)} \\
\hline
\textbf{(1$\times$1) surfaces} \\
Cu-terminated        & 122.5  & 40.7  \\
I-terminated         & 0.8  & -8.2 \\[4pt]
\textbf{Reconstructed (2$\times$2)} \\
Cu-terminated: Cu-vacancy   & --   & 5.7 \\
Cu-terminated: I-trimer     & --   & 8.2 \\
I-terminated: I-vacancy     & --   & 5.6 \\
\end{tabular}
\end{ruledtabular}
\end{table}

We calculated surface energies of both the relaxed (1$\times$1) and the reconstructed surfaces using Eqs.~\ref{001_energy} and \ref{111_energy}, and the corresponding results are summarized in Table~\ref{tab:table2}. The surface energies reported in Table~\ref{tab:table2} were evaluated at $\Delta\mu_{\mathrm{Cu}}=0$, corresponding to the Cu-rich limit. For the (1$\times$1) surfaces along both (001) and (111) planes, the I-terminated surface is more stable than the Cu-terminated surface, in agreement with the GGA-PBE results of Zhu \textit{et al.}~\cite{zhu2013stability} (Fig.~S7 in the SM). The surface energy is a fundamental quantity that governs surface structure, reconstruction, roughening and the equilibrium shape of a crystal~\cite{tran2016surface}, and a positive value is required for a surface to be stable against spontaneous cleavage. The negative surface energy obtained for the (1$\times$1) I-terminated (111) surface ($-8.2$~meV/\AA$^2$) therefore cannot be interpreted as evidence of a thermodynamically stable surface.  An uncompensated polar termination cannot exist in equilibrium, and the energies of the two conjugate (111) faces are defined only up to the partition adopted in the wedge construction. Only their sum, and differences between reconstructions on the same termination, are unambiguous. Among the Cu-terminated reconstructed surfaces, we have observed that the surface with a Cu-vacancy has lower surface energy than the one with an I-trimer. The inward relaxation of Cu atoms on the Cu-terminated surface is driven by the enhancement of Cu-3d and I-5p hybridization with subsurface iodine atoms, which lowers the surface energy without introducing mid-gap states, as confirmed by the PDOS (panel (a) of Fig.~\ref{pdos}), which shows that the bulk-like Cu-3d and I-5p hybridization character~\cite{liu2021engineering} is maintained in the near-surface region. Though the I-trimers help stabilize the surface by passivating dangling bonds, the difference in surface energies primarily arises from the arrangement of Cu atoms at the surface. As compared to the former case (i.e. panel (b)), in panel (d) of Fig.~\ref{str}, one Cu atom attains its equilibrium position, which is nearer to the Cu-I sub-layer and thus increases the surface energy. For the I-terminated reconstructed surfaces, we found that the surface with Cu trimer is the least favourable one among all the reconstructed surface configurations considered (Fig.~S10 in the SM). Nevertheless, our calculations reveal that the I-terminated surface with an I-vacancy (panel (b) of Fig.~\ref{strI}) is the most stable surface. It was noted that this surface and Cu-terminated surface with a Cu-vacancy differ in surface energy by only 0.1~meV/\AA$^2$, a difference that lies below the accuracy with which the two conjugate faces can be separated and that should therefore be read as a degeneracy, with the energy ordering left unresolved. In both cases, the vacancy induces a 3:4 surface stoichiometry within the 2$\times$2 supercell. On the Cu-terminated surface, a Cu-vacancy reduces the excess positive charge, whereas on the I-terminated surface, removing an I atom lowers the excess negative charge. This near-equivalence in surface energy indicates that both reconstructions are equally effective at compensating the polar instability. The equivalence is in fact exact and not accidental. The 3:4 stoichiometry produced by either vacancy corresponds to the quarter of the nominal layer charge that cancels the macroscopic dipole, as shown in Sec.~\ref{sec:level2}, so the two surfaces realize the same compensation mechanism and differ only in whether the compensating charge is withdrawn from the cation or from the anion sublattice. A single vacancy per (2$\times$2) cell is thus sufficient on its own, and the buckling of the neighbouring atoms that accompanies it redistributes charge locally without altering the compensating charge already fixed by the stoichiometry. The trimer reconstructions compensate the polarity along a different route. They leave the terminating layer complete and add three atoms per (2$\times$2) cell, so the compensating charge cannot come from the surface composition and must be supplied instead by charge redistribution within the trimer and in its bonds to the substrate. That this route is less effective is visible in the energetics, the I-trimer lying 2.5~meV/\AA$^2$ above the Cu-vacancy surface and the Cu-trimer being the least favourable configuration of all, and in the electronic structure, since the I-trimer surface retains empty, partially non-bonding I~5$p$ states in the gap, whereas the Cu-vacancy surface leaves no state in the gap at all. The near-degeneracy of the two vacancy terminations aligns with the general understanding in polar surface physics that surface energy is determined by how effectively the polar instability is compensated, independently of the specific reconstruction pathway~\cite{noguera2000polar}. Studies on polar ionic surfaces show that once the intrinsic surface dipole is sufficiently compensated whether through cation vacancies, anion vacancies, or adsorbate-induced reconstruction, comparable energies arise when the dipole cancellation is equivalent~\cite{mora2017polar}. 

An instructive comparison can be drawn between the I-trimer on the Cu-terminated surface and the I-vacancy on the I-terminated surface, since both create effectively iodine-rich environments with the same number of I atoms present in the top layer of the 2$\times$2 supercell. However, the I-terminated surface with an iodine vacancy is energetically more favorable, owing to two distinct factors. First, in panel (b) of Fig.~\ref{strI}, all I atoms reside at their ideal bulk lattice positions, whereas the I atoms within the trimer cluster (panel (d) of Fig.~\ref{str}) are geometrically constrained, leading to non-negligible lattice strain and enhanced repulsive anion--anion (I$^-$--I$^-$) interactions. Second, in the strongly ionic compound CuI, structural stability is critically governed by Cu--I orbital hybridization. This hybridization is naturally preserved in the I-vacancy termination but is substantially weakened in the Cu-terminated surface with an I-trimer, where the I atoms lack the proper Cu coordination environment needed to sustain effective Cu--I orbital overlap. These two factors together account for the lower stability of the I-trimer relative to the I-vacancy surface.

The surface energy phase diagram of the three most favorable surfaces at $T=0$~K is shown in Fig.~S11 of the SM, where the surface energies are plotted as a function of $\Delta\mu_{\mathrm{Cu}}$ between the I-rich limit, $\Delta\mu_{\mathrm{Cu}} = \Delta H_f(\mathrm{CuI}) \approx -0.6$~eV, and the Cu-rich limit, $\Delta\mu_{\mathrm{Cu}} = 0$. The most stable reconstruction changes twice within this range. The I-terminated surface with an I-vacancy is the most stable only in a narrow window at the Cu-rich limit, down to $\Delta\mu_{\mathrm{Cu}} \approx -0.003$~eV, a direct consequence of the near-degeneracy of the two vacancy surfaces at $\Delta\mu_{\mathrm{Cu}} = 0$. The Cu-terminated surface with a Cu-vacancy is then favoured down to $\Delta\mu_{\mathrm{Cu}} \approx -0.07$~eV. Below this value, the Cu-terminated surface with an I-trimer, which contains three additional I atoms per (2$\times$2) cell, becomes the most stable reconstruction and remains so down to the I-rich limit. The I-trimer reconstruction is therefore the thermodynamically preferred termination under I-rich conditions, while the Cu-vacancy and the I-vacancy reconstructions prevail under moderately and strongly Cu-rich conditions, respectively.

\subsection{Electronic properties}

\begin{figure}[htbp]
\centering
\includegraphics[width=0.95\columnwidth]{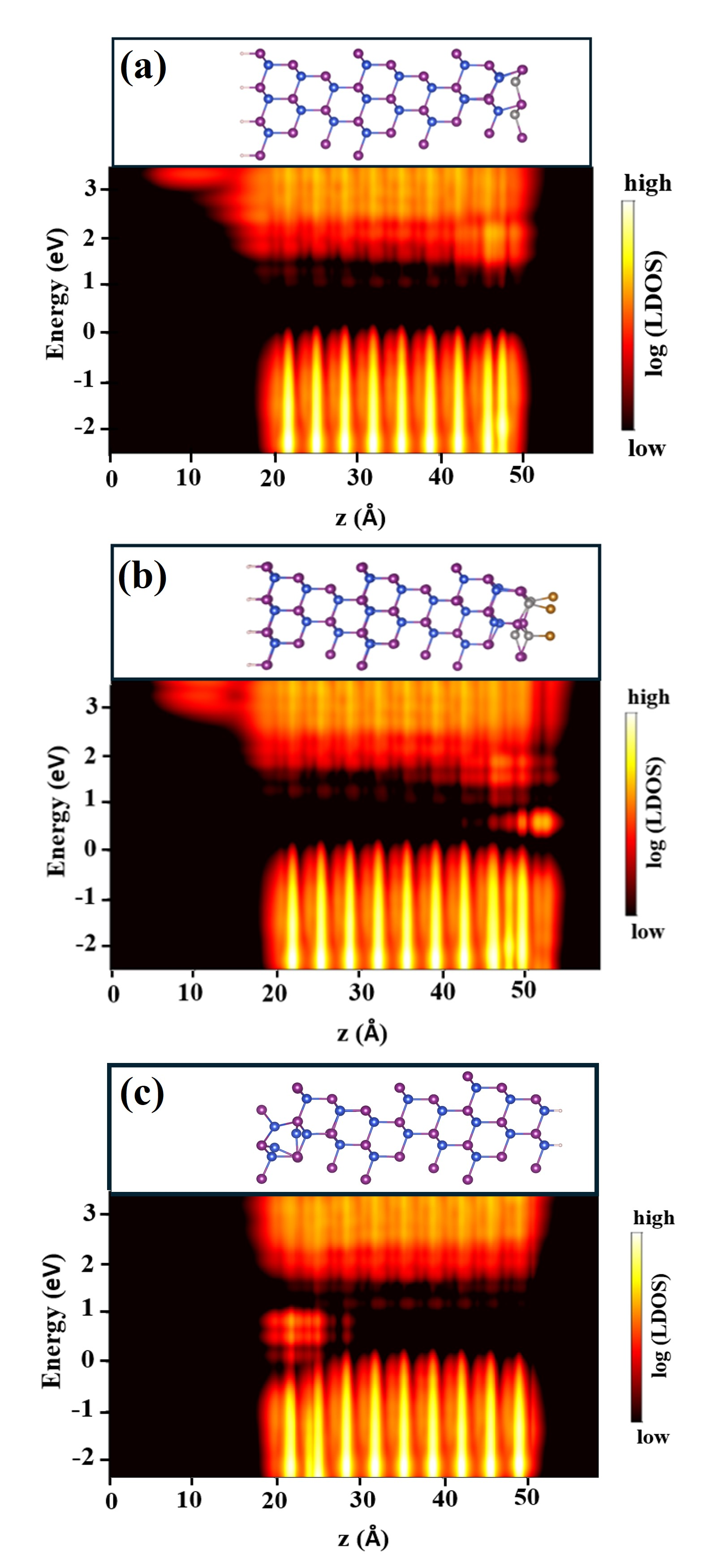}
\caption{Local density of states (LDOS) of (a) the type-A Cu-terminated surface with a Cu-vacancy, (b) with an I-trimer, and (c) the I-terminated surface with an I-vacancy.}
\label{ldos}
\end{figure}

\begin{figure*}[htbp]
\centering
\includegraphics[width=1\textwidth]{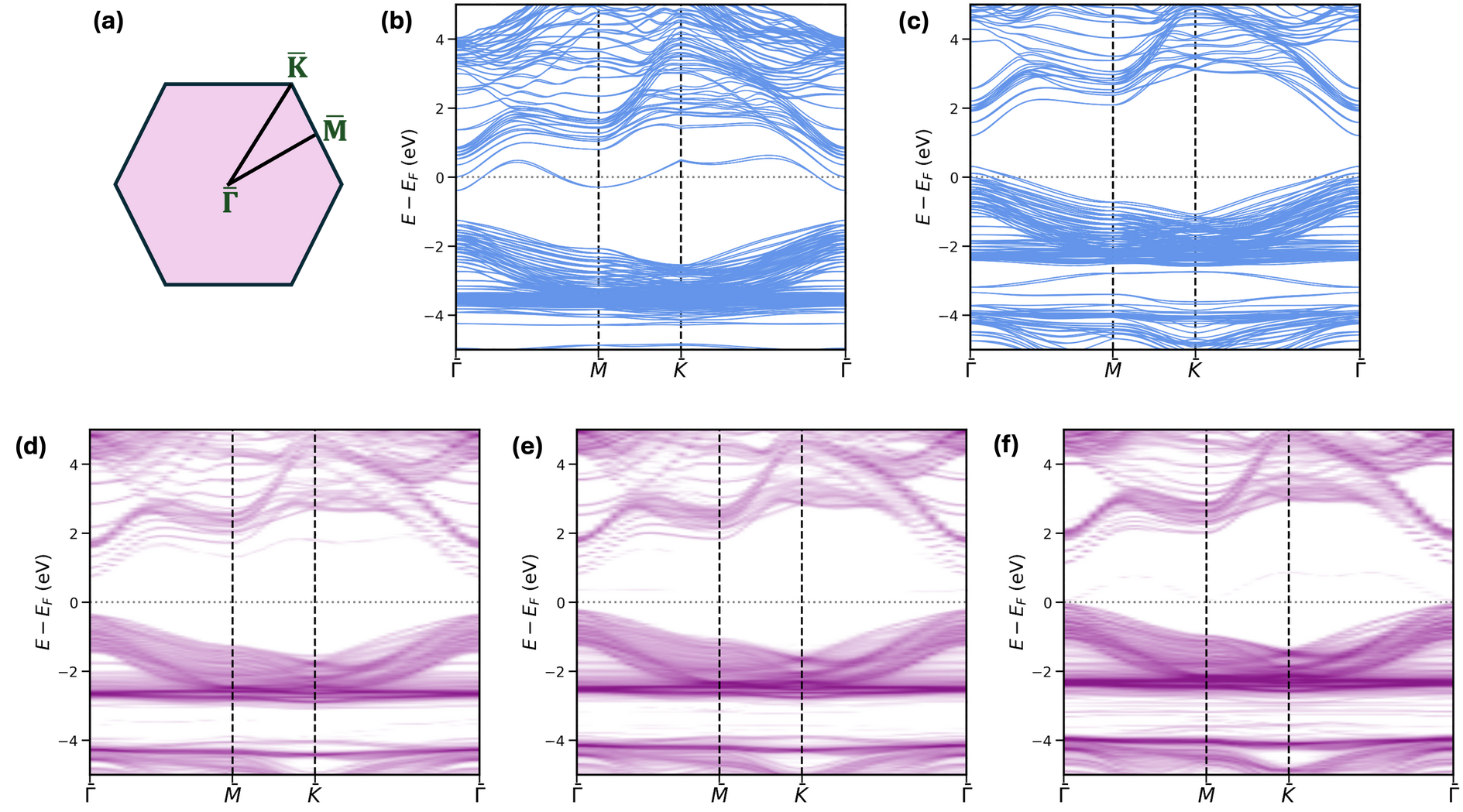}
\caption{(a) 2-dimensional hexagonal BZ. Electronic band structures of the (1$\times$1) (b) Cu-terminated (type-A) and (c) I-terminated surfaces (blue), calculated along the high-symmetry path of the surface Brillouin zone (BZ). These are compared with the band structures of the 2$\times$2 reconstructed surfaces (purple), unfolded onto the primitive BZ of the (1$\times$1) slab along the same path: the Cu-terminated surface with (d) a Cu vacancy and (e) an I trimer, and (f) the I-terminated surface with an I vacancy. The Fermi level (E$_F$) denoted by dashed line is set to zero.}
\label{band}
\end{figure*}

\begin{figure*}[htbp]
\centering
\includegraphics[width=0.8\textwidth]{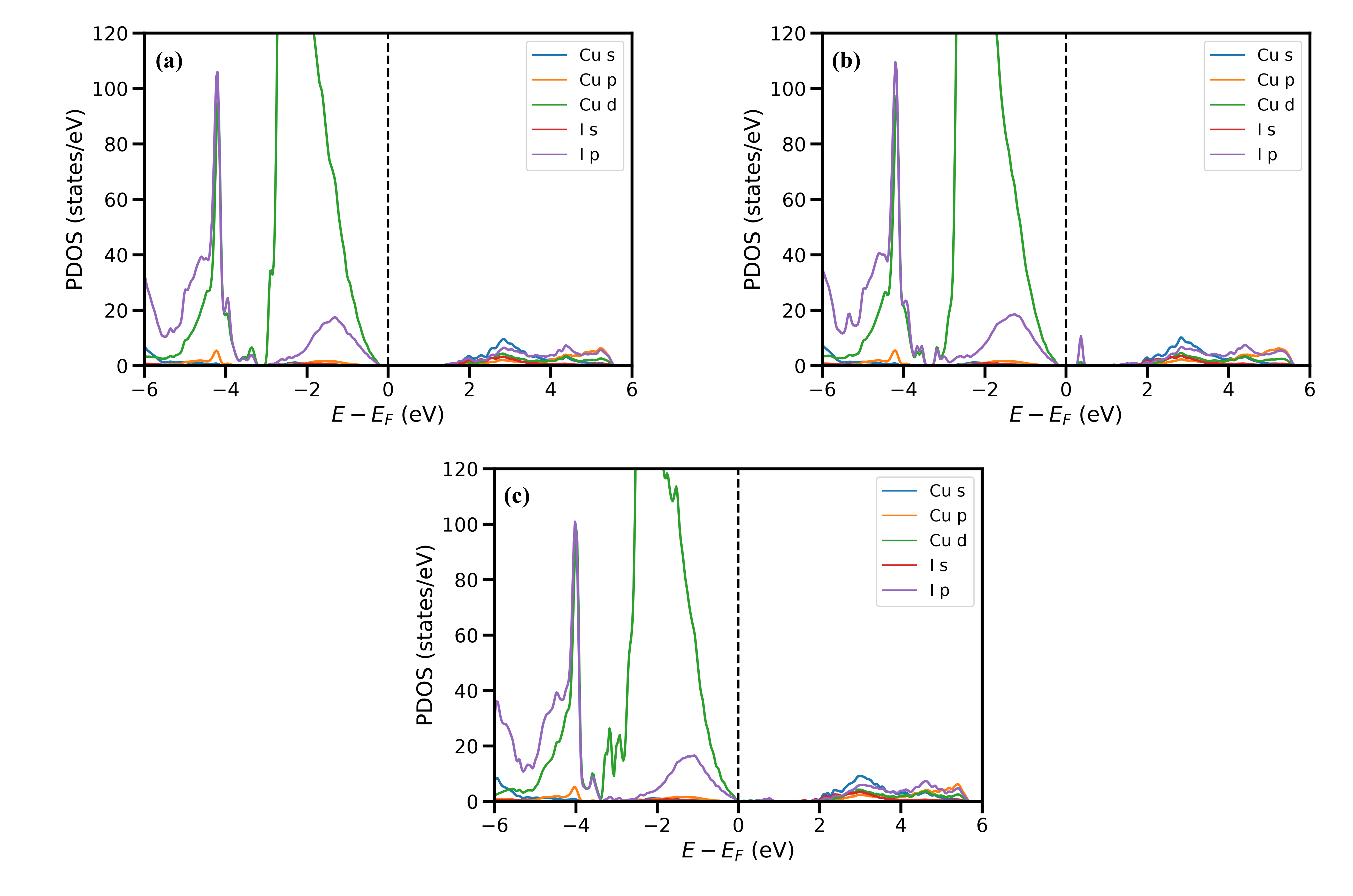}
\caption{Atoms and orbital angular momentum projected density of states (PDOS) of (a) the type-A Cu-terminated surface with a Cu-vacancy, (b) with an I-trimer, and (c) the I-terminated surface with an I-vacancy.}
\label{pdos}
\end{figure*}

To study the electronic nature of the preferable surfaces, we constructed the local density of electronic states along the c-axis of the slab. Layer-resolved DOS reveals that the topmost surface layer has a distinct LDOS compared to inner layers.

First, we performed the calculation for the (1$\times$1) surfaces including dipole correction and hydrogen passivation to the other side of the slab. Fig.~\ref{pass} demonstrates the importance of the dipole correction: the tilted electrostatic potential is flattened as the induced artificial electric field cancels the dipole moment caused by the asymmetric charge distribution in the slab. The relaxed (1$\times$1) Cu-terminated surface undergoes a strong relaxation into a $\beta$-CuI-like surface layer, preserving the (1$\times$1) periodicity, and shows metallic behavior (panel (d) of Fig.~\ref{pass}), owing to the mobile Cu ions~\cite{liu2021engineering}. This observation further supported by the band structure plot shown in the panel (b) of Fig.~\ref{band}.

Fig.~\ref{band} (panels (d)-(f)) represents the EBS of reconstructed surfaces along the high symmetry path ($\bar{\Gamma} \rightarrow \bar{M} \rightarrow \bar{K} \rightarrow \bar{\Gamma}$) in the surface Brillouin zone, unfolded onto the primitive BZ of the (1$\times$1) slab. The Cu-terminated surface with a Cu-vacancy is semiconducting, with no states in the gap, as shown by the LDOS in panel (a) of Fig.~\ref{ldos}. The band structure (panel (d) of Fig.~\ref{band}) and the PDOS in panel (a) of Fig.~\ref{pdos} confirm that no surface states appear in the gap. When the Cu-terminated surface has an I-trimer on top, it exhibits the surface states in the mid-gap with faded electronic states until the two Cu-I sub-layers as shown in panel (b) of Fig.~\ref{ldos}. For this reconstructed surface, the LDOS was first evaluated using PBEsol functional, which revealed the surface states within the gap region. To ensure that these states do not originate from the conduction band due to the band gap underestimation of semilocal functionals, we further performed the calculation using modified HSE functionals. The HSE-based result (Fig.~S12 in the SM) confirms that these states are true surface states and are not artifacts arising from the conduction band derived extended states. The band structure (panel (e) of Fig.~\ref{band}) shows isolated bands lying within the gap, confirming these as genuine surface states lying just above the valence band edge. The presence of these states is also reflected in the PDOS (panel (b) of Fig.~\ref{pdos}), pronounced electronic states can be seen above the Fermi level, predominantly contributed from I p-orbitals. Furthermore, electronic localization function (ELF) analysis (Fig.~S13 in the SM) interprets the moderate electron localization showing the covalent bonding between I trimer and underlying Cu atoms. Excess surface iodine is indeed known to increase thin-film resistivity through surface trap formation, reducing carrier mobility~\cite{amalina2013investigation}. For the I-terminated reconstructed surface with an I-vacancy, two electronic states are visible and distinct in the gap, dispersing similarly up to the second Cu-I sub-layers (panel (c) of Fig.~\ref{ldos}). To determine whether these states are true, localized surface states or are instead derived from the conduction band, we further examined this surface via its band structure and projected density of states (PDOS). The band structure (panel (f) of Fig.~\ref{band}) reveals that these bands exhibit significant dispersion, and are not the trap or localized mid-gap states shown in I-trimer surface. The PDOS (panel (c) of Fig.~\ref{pdos}) shows that these delocalized states are derived from Cu $s$ orbitals and lie close to the valence band edge. Additionally, the near-closure of the band gap is consistent with experimental reports attributing a red emission band in CuI to iodine vacancies~\cite{lin2016luminescence,zhang2022study}. 

We further carried out the surface auto-compensation analysis for the three energetically preferred reconstructed surfaces (see section 8.3 of the SM). Both vacancy reconstructions are exactly auto-compensated, with no excess electrons. In the (2$\times$2) cell the vacancy leaves three dangling bonds on the terminating species and exposes three dangling bonds of the opposite species. Since a Cu dangling bond carries 1/4 electron that must be emptied and an I dangling bond lacks 1/4 electron to complete its lone pair, the two contributions cancel exactly for the Cu-vacancy and the I-vacancy alike, as required by the electrostatic argument of Sec.~\ref{sec:level2}. Consistently, the Cu-vacancy surface exhibits no surface state. The I-trimer reconstruction is auto-compensated as well, with no excess electrons, so that the surface states it introduces in the gap are either filled or empty and no band is left partially occupied. This is consistent with the I~5$p$ states lying above the Fermi level in panel (b) of Fig.~\ref{pdos}. Consequently, the dispersive in-gap bands of the I-vacancy surface are not associated with excess electrons introduced by the reconstruction. Since the dangling bonds of the three Cu atoms exposed by the vacancy are empty, these bands are expected to be unoccupied surface states derived from Cu $s$ orbitals.

The work functions of the CuI reconstructed surfaces were extracted from the planar-averaged local potential along the $c$-axis of the respective slab models; the potential profiles are shown in the Fig.~S14 in the SM. The Cu-terminated surface with a Cu-vacancy has a work function of 4.34~eV, the surface with an I-trimer yields 4.70~eV, and the I-terminated surface with an I-vacancy yields 4.47~eV. These values reflect the interplay of two coupled factors: the vacuum level $E_\text{vac}$, governed by the surface dipole arising from the termination and reconstruction, and the Fermi level $E_F$, which in a semiconductor depends on defects, doping, and surface band bending~\cite{kahn2016fermi,koch2007organic,noguera2000polar}.

On the Cu-terminated surface, the distinctively low work function of the Cu-vacancy reconstruction indicates a large negative surface dipole step $\Delta V$ that lowers the vacuum level. The Cu-vacancy disrupts the surface charge density through atomic rumpling and charge redistribution in the outer bilayers, reducing the work function. For the I-trimer on the Cu-terminated surface, the electronegative iodine cluster draws electron density away from the underlying Cu atoms, concentrating negative charge on the vacuum side and leaving a positive deficit on the bulk side. This inward-oriented surface dipole raises the electrostatic potential just above the surface, creating a positive $\Delta V$ step that lifts $E_\text{vac}$ and increases the work function. On the I-terminated surface, the intrinsically strong dipole from the electronegative outermost iodine layer is partially relieved by the I-vacancy, which reduces the negative surface charge density, weakens the inward-pointing dipole, and moderates the work function.

The calculated work function difference between the Cu- and I-terminated reconstructed surfaces is 0.13~eV, notably smaller than the 0.4~eV reported by Ramadan \textit{et al.}~\cite{ramadan2016selecting}. This discrepancy arises from two sources: the fully relaxed reconstructed surfaces in our calculations may differ from experimentally realized surfaces, which are often kinetically quenched at room temperature; and GGA-level functionals such as PBEsol typically underestimate the work function by 0.2--0.4~eV relative to hybrid functionals~\cite{hinuma2019band}. The experimental range of 4.7--5.4~eV for CuI thin films~\cite{kaushik2017thermal,yoon2016thickness,jeon2024fabrication} further reflects the high sensitivity of this quantity to surface composition and history; notably, ambient humidity alone can reduce the work function by nearly 1~eV~\cite{crovetto2020water}. The reconstruction-dependent variation in work function found here is consistent with the first-principles study of Lee \textit{et al.}~\cite{lee2020atomic}, who showed that work function modulations in ultrathin CuI layers on Cu(111) are governed primarily by charge transfer effects, with surface polarization playing a secondary role; our results similarly show that the dominant contribution to the work function difference between reconstructions arises from the distinct surface dipoles established by the charge redistribution associated with each vacancy or trimer configuration.

A closer examination of the I-trimer mid-gap states reveals their orbital character, spatial extent, and coupling to the bulk. The projected DOS shows that the in-gap peak is predominantly of I~5$p$ character, arising from partially non-bonding $p$ orbitals of the trimer iodine atoms that lack the full Cu-I coordination of a regular bulk site. The LDOS (panel (b) of Fig.~\ref{ldos}) shows that the state amplitude decays within the first two Cu-I bilayers, confirming strong spatial confinement at the surface. In the surface band structure (panel (e) of Fig.~\ref{band}), these states appear as isolated bands lying entirely within the projected bulk gap, without resonance coupling to bulk continuum states. This decoupling from extended bulk eigenstates means that carriers relaxing into these traps face a strong momentum and symmetry mismatch for re-emission into bulk bands, making non-radiative recombination the dominant decay channel - consistent with the reported increase in resistivity and reduction in carrier mobility in iodine-rich CuI films~\cite{amalina2013investigation}.

\begin{table*}[htbp]
\caption{Summary of electronic properties of CuI reconstructed surfaces.}
\label{tab:surface_properties}
\begin{ruledtabular}
\begin{tabular}{lcccc}
\textbf{Reconstructed surfaces}  \ & \textbf{Surface energy (meV/\AA$^2$)}  \ & \textbf{States in the gap} \ & \textbf{Work function (eV)} \\
\hline
 Cu-terminated with Cu-vacancy & 5.7  & none & 4.34 \\
 Cu-terminated with I-trimer & 8.2  & localized I $p$ mid-gap states & 4.70 \\
 I-terminated with I-vacancy & 5.6 & dispersive Cu $s$ bands & 4.47 
\label{table3}
\end{tabular}
\end{ruledtabular}
\end{table*}

A comparative summary of the calculated surface energies, states in the gap and work functions of the CuI reconstructed surfaces is provided in Table \ref{table3}. An examination of the calculated surface energies shows that the relative stability of the reconstructed surfaces depends strongly on the defect configuration. In addition, noticeable variations in the work function are observed among the different reconstructions, indicating that surface defects significantly influence the electronic properties of CuI. The control of surface termination and corresponding defect configuration can play a crucial role in tailoring the surface properties of CuI for potential device applications.

\section{\label{sec:level4}Conclusion}

In summary, we have characterized the structural stability and electronic properties of vacancy and trimer reconstructions on the polar CuI (111) surface using DFT. For the (1$\times$1) surfaces along both (001) and (111) orientations, I-terminated faces are energetically preferred over Cu-terminated ones, in agreement with prior GGA-PBE calculations~\cite{zhu2013stability}. Among the reconstructed (2$\times$2) surfaces, the Cu-terminated Cu-vacancy and I-terminated I-vacancy reconstructions are nearly degenerate in surface energy, degenerate within the accuracy of our approach, and are the most stable terminations under Cu-rich conditions, reflecting effectively equivalent polarity compensation mechanisms. The surface energy phase diagram shows, however, that the I-vacancy surface is favoured only in a narrow window of about 3~meV at the Cu-rich limit and the Cu-vacancy surface down to $\Delta\mu_{\mathrm{Cu}} \approx -0.07$~eV, while the I-trimer surface becomes the most stable termination over the remaining, I-rich part of the chemical potential range. The three most favorable reconstructions exhibit distinct electronic characters: the Cu-vacancy surface is semiconducting and free of states in the gap, making it a strong candidate as a hole transport layer, though it requires encapsulation against oxidation and moisture~\cite{storm2021evidence}; the I-vacancy surface hosts dispersive Cu $s$-derived bands in the gap, close to the valence band edge; and the I-trimer surface hosts localized I~5$p$ mid-gap states that act as recombination centers, detrimental to optoelectronic performance but potentially exploitable in sensing or resistive switching applications, consistent with the broader principle that localized defect-derived trap states in CuI can be functionally exploited for charge-trapping-based device behavior, as demonstrated for vacancy-related traps in CuI memristors~\cite{deb2025bias}. The calculated work functions span 4.34--4.70~eV across the three reconstructions, reflecting their distinct surface dipoles. These reconstruction-dependent properties determine how each surface responds to oxygen exposure: controlled O$_2$ incorporation at I-vacancy sites enhances p-type doping~\cite{darnige2023insights} and raises the work function toward values favorable for solar cell hole-selective contacts~\cite{haggren2022cui,liu2021key}, while uncontrolled oxidation at Cu-vacancy or I-trimer sites risks converting their well-defined electronic character into resistive, trap-rich interfaces.

The present results provide an atomic-level basis for understanding these reconstruction-dependent oxygen effects. The phase diagram established here implies that the reconstruction present at the device interface, and hence the dominant oxygen interaction pathway, is controlled by the chemical potential during growth. Cu-rich conditions stabilize the two vacancy terminations, which can coexist close to the Cu-rich limit, whereas I-rich conditions stabilize the I-trimer. On the I-vacancy surface, which forms under strongly Cu-rich conditions, the I-vacancies are equilibrium sites naturally predisposed to the beneficial O$_2$ substitution and electron-transfer passivation mechanisms described above. Our calculated baseline work function of 4.47~eV for this surface lies well below the experimentally reported value of $\sim$6~eV reached after oxygen incorporation~\cite{haggren2022cui}, and the shift is consistent with the combined action of acceptor-level formation, which moves $E_f$ deeper into the gap, and an increase in the surface dipole caused by the electronegative oxygen substituent. On the Cu-vacancy surface, the lower work function (4.34~eV) and the presence of undercoordinated Cu sites create a different regime: uncontrolled oxidation of Cu can introduce deep Cu-oxide trap states, converting the trap-free gap identified here into a resistive, trap-rich interface~\cite{storm2021evidence}. The I-trimer surface faces the most complex situation: the localized I~5$p$ mid-gap states identified above already degrade carrier transport before any oxygen exposure, and the trimer geometry, which is thermodynamically stable under I-rich conditions, offers reactive adsorption sites that ambient oxygen or moisture can restructure, potentially altering the trap density in an uncontrolled way. Taken together, these results underscore that the impact of oxygen on CuI device performance is a reconstruction-specific process, and that growth conditions offer a handle to select it. Cu-rich growth suppresses the I-trimer surfaces and their mid-gap trap states in favour of the vacancy terminations, and only close to the Cu-rich limit does the I-vacancy termination, with its beneficial passivation pathway, become accessible. I-rich growth, on the contrary, favours trap-rich I-trimer surfaces, which makes encapsulation and interface control particularly critical under these conditions.

\section{\label{sec:level5}Acknowledgements}

This work was supported by the Deutsche Forschungsgemeinschaft (DFG) through research unit FOR 2857 (P08) under Project No. 4227030027 . The authors are grateful to Project P04 for the valuable initial exchange of information and scientific discussions that provided useful input during the early stages of this study. The authors acknowledge the Leibniz Supercomputing Center for providing computational resources (project no. pn68le).


\bibliography{references}

\end{document}